\documentclass[%
 aip,
 amsmath,amssymb,
 reprint,%
]{revtex4-1}

\usepackage{graphicx}
\usepackage{bm}
\usepackage{siunitx}
\usepackage[caption=false]{subfig}
\usepackage{xcolor}
\usepackage{braket}
\usepackage{hyperref}
\usepackage[english]{babel}

\usepackage{changes}

\makeatletter
\def\@email#1#2{%
 \endgroup
 \patchcmd{\titleblock@produce}
  {\frontmatter@RRAPformat}
  {\frontmatter@RRAPformat{\produce@RRAP{*#1\href{mailto:#2}{#2}}}\frontmatter@RRAPformat}
  {}{}
}%
\makeatother
\begin{document}

\title[A Telecom Photon-Pair Source from a PPLN Micro-Ring Resonator for Quantum Networks]{A Telecom Photon-Pair Source from a PPLN Micro-Ring Resonator for Quantum Networks}

\author{J. Petrovic}
\affiliation{Department of Applied Physics, University of Geneva, Geneva, Switzerland}
\affiliation{Geneva Quantum Centre, University of Geneva, Geneva, Switzerland}
\author{M. Wu}%
\affiliation{Department of Applied Physics, University of Geneva, Geneva, Switzerland}
\affiliation{Geneva Quantum Centre, University of Geneva, Geneva, Switzerland}
\author{N. Kuznetsov}%
 \affiliation{Laboratory of Photonics and Quantum Measurements, \'Ecole Polytechnique F\'ed\'erale de Lausanne (EPFL), Lausanne, Switzerland}
 \author{Z. Li}
 \affiliation{Laboratory of Photonics and Quantum Measurements, \'Ecole Polytechnique F\'ed\'erale de Lausanne (EPFL), Lausanne, Switzerland}
\author{T. Kippenberg}
\affiliation{Laboratory of Photonics and Quantum Measurements, \'Ecole Polytechnique F\'ed\'erale de Lausanne (EPFL), Lausanne, Switzerland}
\author{T. Brydges}
\email{tiffany.brydges@unige.ch}
\affiliation{Department of Applied Physics, University of Geneva, Geneva, Switzerland}
\affiliation{Geneva Quantum Centre, University of Geneva, Geneva, Switzerland}

\date{\today}

\begin{abstract}
Integrated photonics is a highly promising avenue for the development of compact, field-deployable photon sources for quantum networks. Entangled photon-pairs are a crucial resource for enabling quantum networks, however real-world networks need the robustness and stability of integrated sources for full deployment. This work presents an integrated entangled photon-pair source at telecom wavelengths, based on a periodically-poled thin-film lithium niobate micro-ring racetrack resonator interfaced with fibre-based, off-the-shelf components. The source generates energy-time entangled photon-pairs with a raw two-photon interference visibility of 0.91$\pm$0.01, and background-subtracted net visibility of 0.95$\pm$0.01. In a proof-of-principle demonstration, the potential of the source for use in real-world quantum networks is shown by distribution of one photon of the pair through a deployed fibre network in a loop-back configuration spanning 11.2\,km. A raw(net) visibility of 0.79$\pm$0.01(0.95$\pm$0.02) shows entanglement sufficient to violate a Bell inequality remains after distribution through the network. This work demonstrates the utility of these devices as entangled photon-pair sources for deployed quantum networks through a simple, flexible setup using primarily off-the-shelf components.
\end{abstract}

\maketitle

\section{\label{sec:intro} Introduction}

Quantum networks are predicted to have an important impact on the world \cite{Wehner:2018}, with applications to multiple different quantum technology sectors \cite{Thew:2007, Kimble:2008, Marchese:2023, Main:2025}. Many current state-of-the-art implementations of quantum networks use large, bulky setups \cite{Rivera:2021, Pompili:2021}, which hinder real-world deployment of the technology. An alternative to such setups is the use of integrated photonics to package large numbers of the required components together in a field-deployable manner \cite{Moody:2022}. Sources where both the pump and generated photons are compatible with the C-band can be advantageous in their direct utilisation of the existing telecommunications infrastructure and components.

Promising implementations of integrated photon pair sources are those based on micro-ring resonators (MRRs), which have already demonstrated potential for enabling quantum networks \cite{Engin:2013,Silverstone:2015,Reimer:2016,Faruque:2018,Ma:2020,Oser:2020,Samara:2021,Steiner:2021}. Many of these implementations have used platforms such as silicon or silicon nitride, due to the advantageous material properties and maturity of the fabrication process \cite{PsiQuantum:2025}. However, these materials typically lack an intrinsic second order non-linear response, relying instead on photon generation through $\chi^{(3)}$, which limits their achievable brightness and prevents active tuning without the introduction of additional materials \cite{Brydges:2023}. In contrast, lithium niobate, and in particular thin-film lithium niobate (TFLN), is emerging as a strong platform for quantum-network compatible photon-sources\cite{Kim:2026}, possessing a large electro-optic coefficient and broad optical transparency (from visible to mid-infrared) \cite{Zhu:2021}. Previous work has demonstrated the use of periodically-poled straight waveguides as bright sources of on-chip entangled photons \cite{Arahira:2012, Zhao:2020, Zhang:2021, Kim:2026}. Of particular relevance here are the very recent advances in waveguide-scale periodic poling of micro-ring racetrack resonators \cite{Cui:2026}, which has opened up the potential for on-chip cavity enhancement of $\chi^{(2)}$ processes, enabling high-brightness cavity-based sources on chip \cite{Mohanraj:2026} with significant multiplexing capacity \cite{Chaudhari:2026}. Moreover, key components such as electro-optic modulators \cite{Wang:2018, Jin:2019, Li:2026} and filters \cite{Prencipe:2021} can be fully integrated on a single chip, leading to mass manufacturable, compact quantum systems.

\begin{figure*}[t]
    \centering
    \includegraphics[width=0.9\linewidth]{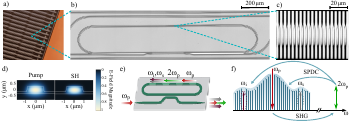}
    \caption{a) Photograph of the photonic chip used in this work. b) False-colour microscope image of the racetrack resonator. c) Two-photon microscope image of the periodically poled region taken before fabrication of the photonic circuit. d) Simulated mode profiles for pump (left) and SH (right) waves. e) Illustration of PPLN racetrack resonator. f) Detailed description of cascaded $\chi^{(2)}$-$\chi^{(2)}$ process, where the pump at $\sim$1550\,nm first undergoes SHG to $\sim$775\,nm, which drives the SPDC process to generate non-degenerate signal and idler pairs at telecom wavelengths.}
    \label{fig:chip}
\end{figure*}

This work demonstrates the use of a TFLN periodically poled microring resonator in a racetrack configuration as an energy-time entangled photon-pair source for deployed quantum networks. The source is pumped using a continuous-wave (CW) laser at telecom wavelength, with photons pairs created through a cascaded $\chi^{(2)}$-$\chi^{(2)}$ process \cite{Arahira:2012, Zhang:2021, Xue:2026}. Although direct pumping near 775\,nm is also possible, relying on a single $\chi^{(2)}$ process, the cascaded approach benefits from the usage of readily available low-noise telecom pump sources and higher fiber-to-chip coupling, which can be optimised for both the pump and photon pairs at the same time. However, additional pump filtering is required in the cascaded scheme. The setup could be easily adapted to pulsed-mode operation, where the photon coherence times of $\tau_{s}=430\,$ps and $\tau_{i}=500\,$ps are in regimes where time-bin rates of at least $\sim$0.5\,GHz could be achieved, however are not so short that complex high-precision timing synchronisation of photons would be necessary \cite{Steinlechner:2017}. The raw two-photon interference visibility of the energy-time entangled photons was measured as 0.91$\pm$0.01, with a background-subtracted visibility of 0.95$\pm$0.01. As a proof-of-principle demonstration of entanglement distribution through a deployed network, one photon of the pair is distributed through part of the Geneva Quantum Network (GQN), using a total fibre length of 11.2\,km arranged in a loop-back configuration. A measured raw two-photon interference visibility of 0.79$\pm$0.01 and background-subtracted visibility of 0.95$\pm$0.02 both demonstrate entanglement sufficient to violate a Bell inequality \cite{Clauser:1969} even after distribution through the deployed fibre. This work demonstrates practical insights into the use of such periodically poled TFLN MRRs as photon sources for deployed quantum networks.

\section{Experimental Scheme}
\subsection{Energy-time Entanglement Characterisation}

\begin{figure*}[t]
    \centering
    \includegraphics[width=0.99\linewidth]{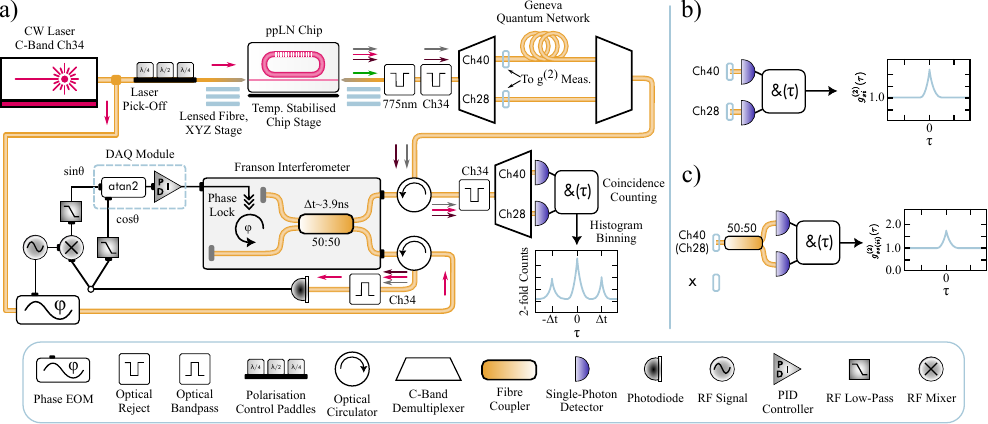}
    \caption{a) Simplified schematic of the photon-pair generation and entanglement measurement setup. The same laser was used for the cavity pump and phase reference for the folded Franson interferometer. Coincidence counting as a function of time delay between the two photon modes was done with a timetagger. The interferometer time delay is labelled as $\Delta t$ here to avoid confusion with the timetag measurement delay variable $\tau$. For $g^{(2)}(\tau)$ characterisation of the source, we routed the photons immediately after demultiplexing to detection configurations shown in b) for cross-correlation between modes, $g^{(2)}_{si}(\tau)$, and c) for auto-correlation, $g^{(2)}_{ss}(\tau)$, of the signal(idler) mode.}
    \label{fig:expsetup}
\end{figure*}

The MRR generates pairs of energy-time entangled photon pairs, also termed signal-idler pairs. These photons are highly correlated in time, but are generated at an uncertain absolute time within the coherence time $\tau_p$ of the pump laser, such that $\tau_p\gg\tau_{s,i}>0$, where $\tau_{s,i}$ is the signal/idler photon coherence time. As we analyse this continuous-variable two-photon state in a discrete time-bin basis, it is instructive to represent the state with a discretised form: $|\psi\rangle \propto \sum_{t}|t,t\rangle_{s,i}$, with the signal (s) and idler (i) modes created at frequencies $\omega_s$ and $\omega_i$ respectively. Time-bin characterisation is performed with an unbalanced Franson-type interferometer, where the interferometer has an optical delay difference between the two arms, $L$ and $S$, where $L-S\gg\tau_{s,i}$, such that no single-photon interference can occur in the interferometer \cite{Franson:1989,Xavier:2025}. This transforms $|\psi\rangle$ into a superposition of time-bin states:

\begin{align}
|\psi_{f}\rangle &\propto \sum_{t}(|t_0, t_0\rangle_{s,i} + e^{i\phi_{i}}|t_0,t_1\rangle_{s,i} \nonumber\\&+ e^{i\phi_{s}}|t_1,t_0\rangle_{s,i} + e^{i(\phi_{i}+\phi_{s})}|t_1,t_1\rangle_{s,i}),
\end{align}
where $t_0=t+S$ and $t_1=t+L$. Hence, the entangled state after the interferometer can be analysed by detecting the relative arrival times of the two photons. If signal and idler take the same path through the interferometer, either the short \textit{or} long path, the relative difference in arrival times for both cases is zero. These two possibilities are thus indistinguishable, and as such their probability amplitudes interfere. Post-selecting on these coincident events, the detected state is: 

\begin{align}
  |\psi_{d}\rangle &\propto \sum_{t}(|t_0,t_0\rangle_{s,i} + e^{i(\phi_{i}+\phi_{s})}|t_1,t_1\rangle_{s,i})
  \nonumber\\&=\sum_{t}(1+e^{i(\phi_{i}+\phi_{s})})|t,t\rangle_{s,i}. 
\end{align}
There is thus a modulation in the measured coincidence counts, $CC$, with the aggregate phase of the two-photon state, such that:

\begin{equation}\label{eq:vis}
CC \propto 1+\mathcal{V}\cos(\phi_{i}+\phi_{s}),
\end{equation}
where $\mathcal{V}$ is the visibility of the state. For $\mathcal{V}>1/\sqrt{2}$, a Bell inequality can be violated, confirming entanglement between signal and idler \cite{Clauser:1969}.

\subsection{Micro-Ring Racetrack Resonator Design}

We used a racetrack microresonator with a designed free spectral range (FSR) of 45\,GHz at telecom wavelength. A photograph of the photonic chip is shown in Fig.~\ref{fig:chip} a), with a microscope image of an individual MRR in b). Several circuits with varied parameters were fabricated on an X-cut LiNbO$_3$ chip, which consists of a 600\,nm-thick MgO-doped LN film and 4.7\,$\mu$m SiO$_2$ insulation layer. To perform periodic poling, we deposited a 100\,nm~thick layer of SiO$_2$ using plasma-enhanced chemical vapor deposition (Oxford PlasmaLab 100) on the chip surface, followed by fabrication of 100~nm-thick comb-shaped aluminum electrodes by the lift-off method using the bilayer resist of PMMA/MMA and E-beam evaporation (Alliance Concep EVA 760). We covered the entire sample with 2\,$\mu$m photoresist (ECI 3027) for protection from electric breakdown, opening the probe pads afterwards. To invert the crystal domains, we applied a short (0.5\,ms rise, 0.5\,ms flat-top, 0.5\,ms fall) high-voltage (HV) pulse (1\,kV, single pulse) to the electrodes using HV DC probes. The poling period was obtained from the numerical finite-element method simulations of the mode profiles and propagation constants at the pump and second-harmonic frequencies and was found to be 4.408\,$\mu$m. An image of the periodically poled region is shown in Fig.~\ref{fig:chip} c), with the simulated mode profiles shown in d). The length of the poling section was 1\,mm, which was chosen as a result of a trade-off between conversion efficiency and cavity FSR -- a longer section would require a larger cavity and closer resonance spacing. In this work, a cascaded scheme is considered where pump light at $\sim$1550\,nm undergoes second harmonic generation (SHG) in the PPLN region to first produce $\sim$775\,nm light, which then further undergoes parametric down-conversion to telecom wavelengths, as shown in Fig.~\ref{fig:chip} e) and f). After poling, we stripped the protective photoresist, Al electrode, and SiO$_2$ insulation layer by step-by-step wet etching, with acetone, TechniEtch Al80, and buffered oxide etch solution, respectively, and proceed to circuit fabrication. A hydrogen silsesquioxane (HSQ) layer of around 900\,nm was coated on the surface as the etching mask. We expose the microresonator pattern by 100\,kV electron-beam-lithography (Raith EBPG5000). After development with \SI{25}{\%} tetramethylammonium hydroxide (TMAH) solution, we transferred the HSQ pattern to the lithium niobate layer by argon ion beam etching (Veeco Nexus IBE350). A following wet etching step based on the high-temperature (\SI{80}{\celsius}) potassium hydroxide (KOH) solution was applied to reduce the redeposition roughness on the sidewalls of the circuit. We used the second E-beam lithography and dry etching step to create a double-layer taper to improve the fiber-to-chip coupling efficiency~\cite{he_low-loss_2019}. Next, we cladded the PPLN circuits by an \SI{1.5}{\micro\meter} hydrogen-free SiO$_2$ layer by inductively-coupled-plasma chemical vapor deposition (ICP-CVD, Oxford PlasmaPro 100)~\cite{qiu_hydrogen-free_2024} and we singulated the chip by consecutively dry etching SiO$_2$, deep Si etching, and cleavage.
The waveguide width of 1.5\,$\mu$m was chosen to increase the overlap between the pump and SH mode while keeping scattering losses sufficiently low. We used a device with a 220-um-long directional coupler and 0.4\,um gap between the cavity and the bus waveguide. The length was chosen to be approximately twice longer than the length necessary for the full telecom power transfer between two waveguides -- this design provides critically coupled resonances at the pump wavelength and allows for the transfer of a portion of the SH power out of the cavity for the characterization of the SHG process.

\subsection{Photon-Pair Soure Experimental Setup}

A schematic of the complete experiment is shown in Fig.\ref{fig:expsetup}. A CW pump laser operating at $\sim$1550\,nm was filtered through the C-band Channel (Ch) 34 and then divided into two paths. One path is coupled into the TFLN chip using lensed fibres, with the chip mounted on a temperature-stabilised stage. The second path (laser pick-off) was used as a reference for active phase stabilisation of the interferometer. In the first path, the pump light at $\sim$1550\,nm undergoes SHG in the MRR to first produce $\sim$775\,nm, which then further undergoes spontaneous parametric down conversion (SPDC) to produce non-degenerate energy-time entangled signal-idler photon pairs at telecom wavelengths. At the output of the PPLN chip, Ch34 rejection filters were used to suppress the pump. We observed that residual out-coupled 775\,nm light from the SHG process was not efficiently rejected by the C-band filters and became a source of on-resonance, out-of-band noise, thus we included 775\,nm-specific rejection filters.

To measure the two-photon interference visibility, both photons were directed into a single actively stabilised folded Franson-type interferometer \cite{Franson:1989} with a path length difference of 3.9\,ns. At the output of the interferometer, the classical stabilisation laser signal was rejected through Ch34 filters, while signal and idler were separated using Ch40 (50\,GHz FWHM) and Ch28 (100\,GHz FWHM) DWDMs respectively, before being sent to superconducting nanowire single-photon detectors (SNSPDs) \cite{Autebert:2020}. Coincidences between the detector signals were recorded at different interferometer phase positions to obtain the two-photon interference fringe. For measurements of the distributed energy-time entanglement through the GQN, a slightly modified setup was used where the photons were immediately demultiplexed after the first set of pump filters by using a Ch40 DWDM, before the signal was distributed through the network and recombined via a second Ch40 DWDM for the Franson interferometer.

\begin{figure}[t]
    \centering
    \includegraphics[width=0.99\linewidth]{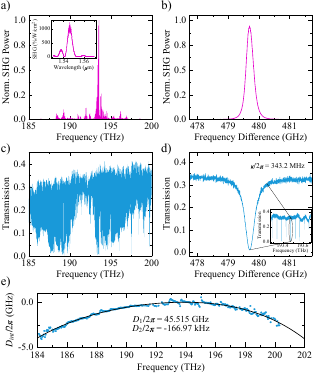}
    \caption{a) Normalized second-harmonic spectrum measured in the PPLN microresonator. Inset: Second-harmonic spectrum and efficiency measured in a 3.5-mm-long straight waveguide with the same cross-section. Horizontal axes indicate pump frequency (pump wavelength in the inset).
    b) SH spectrum at the pump resonance, used in this work.
    c) Calibrated transmission spectrum of the PPLN microresonator. Due to the design of the coupler, the resonant regime transitions from overcoupled at lower frequencies to critically coupled, then to undercoupled, and again to critically coupled and overcoupled at higher frequencies.
    d) Pump resonance, used in this work.
    e) Integrated dispersion of the PPLN microresonator at telecom frequencies.
    }
    \label{fig:classcharac}
\end{figure}

For the interferometer phase stabilisation, we adopted the scheme presented by Rogers et al.\cite{Rogers:2016}. An electro-optic modulator (EOM) created sidebands around the carrier, with all frequencies then sent to the interferometer. At the output of the interferometer, circulators routed the signal to a photodiode, with the detected signal split into two: One was low-pass filtered, providing a cosine signal $V_1 = C_1 + A_1\cos(\theta(\omega))$. The second was mixed with the original RF signal going to the EOM, and low-pass filtered to provide the sine component $V_2 = C_2 + A_2\sin(\theta(\omega))$. Here $C_{1,2}$ and $A_{1,2}$ are signal offsets and amplitudes respectively, while $\omega$ is the carrier frequency. These signals were used by a microcontroller (Teensy 3.2) to calculate the interferometer phase on-the-fly via $\theta(\omega) = \arctan\left[\frac{(V_2 - C_2)A_1}{(V_1 - C_1)A_2}\right]$, and through a PID loop to lock the phase to a chosen set-point through feedback to a piezo fibre-stretcher in the interferometer.

\begin{figure}[t]
    \centering
    \includegraphics[width=0.99\linewidth]{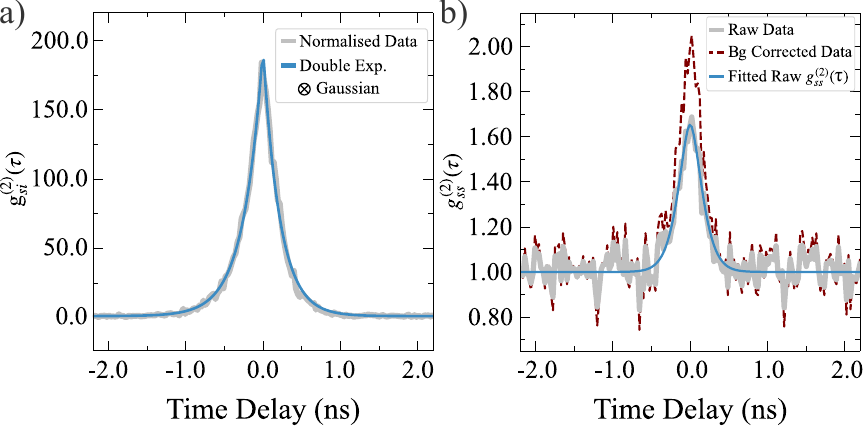}
    \caption{a) Normalised cross-correlation measurement between signal and idler modes. The fit model was the convolution of a double exponential with a Gaussian timing jitter function. The fitted photon linewidths for signal and idler were  $\Gamma_{s}\approx740\,$MHz and $\Gamma_{i}\approx640\,$MHz. The measurements were taken at a probability of pair creation per coherence time of $p\approx6\times10^{-3}$. b) Normalised auto-correlation measurement of the source signal mode. Data is shown in grey, with the fit in blue. The fitted $g^{(2)}_{ss}(0)$ value from the raw data was 1.65$\pm$0.02, with the noise background-corrected value being 1.97$\pm$0.04. This measurement was taken with $p\approx2\times10^{-2}$. The background corrected plot serves only as a visualisation.}
    \label{fig:cross-corr}
\end{figure}

\section{Results}

\subsection{Linear Device Characterisation and SHG}

We characterised the transmission and dispersion of the microresonator using a frequency-swept low-power diode laser spectrometer calibrated using a self-referenced frequency comb. We used the same spectrometer and a preamplified Si photodetector to measure the output SH spectrum with high resolution (Fig.~\ref{fig:classcharac}a) and b)).
We measured the mean intrinsic linewidth for the pump resonance at telecom wavelength as 343\,MHz (Fig.~\ref{fig:classcharac}c) and d)), corresponding to a Q-factor of greater than $5\times10^{5}$. The dispersion of the cavity was normal (Fig.~\ref{fig:classcharac}e)), with $D_2/2\pi$ = -167 kHz, and the device was operated in a singly resonant regime. We used a 3.5-mm-long straight PPLN waveguide with the same cross-section to measure the SHG efficiency ((Fig.~\ref{fig:classcharac}a), inset), which was found to reach approximately 1224\,\%W$^{-1}$cm$^{-2}$. The total loss through the TFLN chip, measured when off-resonant with the cavity, was 9\,dB which can almost exclusively be attributed to $\sim$4.5\,dB loss at each chip facet.

\subsection{Cross-Correlation}
Fig.~\ref{fig:expsetup} c) shows the simplified experimental scheme used to measure the cross-correlation function $g^{(2)}_{si}(\tau)$, with the interferometer removed. Fig.~\ref{fig:cross-corr}a) shows a cross-correlation measurement for a photon generation probability per coherence time of $p~\approx~6\times10^{-3}$. A fit to the data was performed which comprised a double exponential convolved with the Gaussian jitter introduced by the SNSPDs, with resulting bandwiths of $\Gamma_{s}\approx740\,$MHz ($\tau_{s}\approx430\,$ps) and $\Gamma_{i}\approx640\,$MHz ($\tau_{i}\approx500\,$ps). Having $g^{(2)}_{si}(0)\approx180$ is also well beyond the classical limit of 2 \cite{Kuzmich:2003}.

\subsection{Auto-Correlation}

Fig.\ref{fig:expsetup}c) shows the simplified scheme used to measure the unheralded auto-correlation functions $g^{(2)}_{ss}(\tau)$. After separation of the photon pairs in frequency, the signal was directed to a $50:50$ beam splitter, with the recorded coincidence histogram giving the autocorrelation function. Fig.~\ref{fig:cross-corr} b) shows the measured auto-correlation for the signal photons in Ch40. The raw $g^{(2)}_{ss}(0)$ was measured as 1.65$\pm$0.02, with a background-corrected  value of 1.97$\pm$0.04. For computing the correction, we used the method mentioned by Brouri et al.\cite{Brouri:00} and sampled the detection count rates while off-resonance, thus accounting for the uniform (unbunched) noise sources, namely residual pump, Raman noise, and detector/environment dark counts. For both Ch40 detection modes, we could attribute $\sim$20\% of the total counts to unfiltered noise. This could be improved in future work by either increased filtering, or alternatively by pumping at $\sim$775\,nm. The background-corrected $g^{(2)}_{ss}(0)$ indicates we were able to extract high-purity photons\cite{Luo:2015}, even when generated from a CW pump. This can be understood from the detector's temporal resolution being markedly shorter than the coherence time of the photons\cite{Baghdasaryan:2026, Wu:2026}. In such a regime, the detection selects out a single temporal mode, giving high spectral purity \cite{Huang:2010, Samara:2021, Pereira:2026, Chen:2026}.

\begin{figure}[t]
    \centering
    \includegraphics[width=0.99\linewidth]{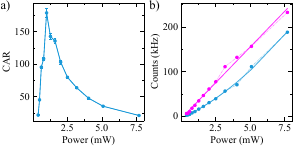}
    \caption{a) Plot of CAR as a function of input power to the chip. b) Corresponding plot of the single photon count rates for signal (blue) and idler (magenta) as a function of input power to the chip. Error bars were calculated assuming Poisson statistics.}
    \label{fig:CAR}
\end{figure}

\subsection{CAR}

A measurement of the coincidence-to-accidental ratio (CAR) as a function of the input power is given in Fig.\ref{fig:CAR} a). The coincidence count rate, $R_{s,i}$, is defined as:

\begin{align}
R_{s,i} = \sum_{-\tau_{c,s}/2}^{\tau_{c,i}/2}R_{cc}(t)dt,
\end{align}
where $\tau_{c,s(i)}$ is the coherence time of the signal(idler), and $R_{cc}(t)$ is the number of raw coincidences in a given time bin. In practice, this value was extracted by measuring the cross-correlation for different pump powers and integrating the (unnormalised) time bins. Shown in Fig.\ref{fig:CAR} b) are the corresponding single photon counts as a function of the input power. Note that due to the \SI{100}{\giga\hertz} filter on the idler arm (Ch28) spanning $\sim$2$\times$FSR of the cavity, significant additional background counts were present which reduced the measured CAR. This can be straightforwardly improved with more suitable filtering.
A summary of all photon-pair characteristics discussed in this section is given in Table~\ref{tab:table1}.

\begin{table}[t]
\caption{\label{tab:table1}
Summary of important parameters for the photon-pair source. $g_{\text{ss}}^{(2)}(0)$ is the background subtracted autocorrelation value. $\eta_{h}$ is the average heralding efficiency as detected between the signal and idler modes.}
\begin{ruledtabular}
\begin{tabular}{cccccccc}
 &CAR &$\Gamma_{\text{S}}$ & $\Gamma_{\text{I}}$ & $g_{\text{ss}}^{(2)}(0)$ & $\eta_{h}$\\
\hline\noalign{\vskip 4pt}
 & 180 & 740\,MHz & 640\,MHz & 1.97$\pm$0.04 & $\sim0.3\%$\footnote{This value is impacted by the high noise background and transmission loss, which directly diminish the uncorrected efficiency (calculated using raw singles and coincidence rates). Both factors can be improved with more specialised filters.}\\
\end{tabular}
\end{ruledtabular}
\end{table}

\begin{figure*}[t]
    \centering
    \includegraphics[width=0.99\linewidth]{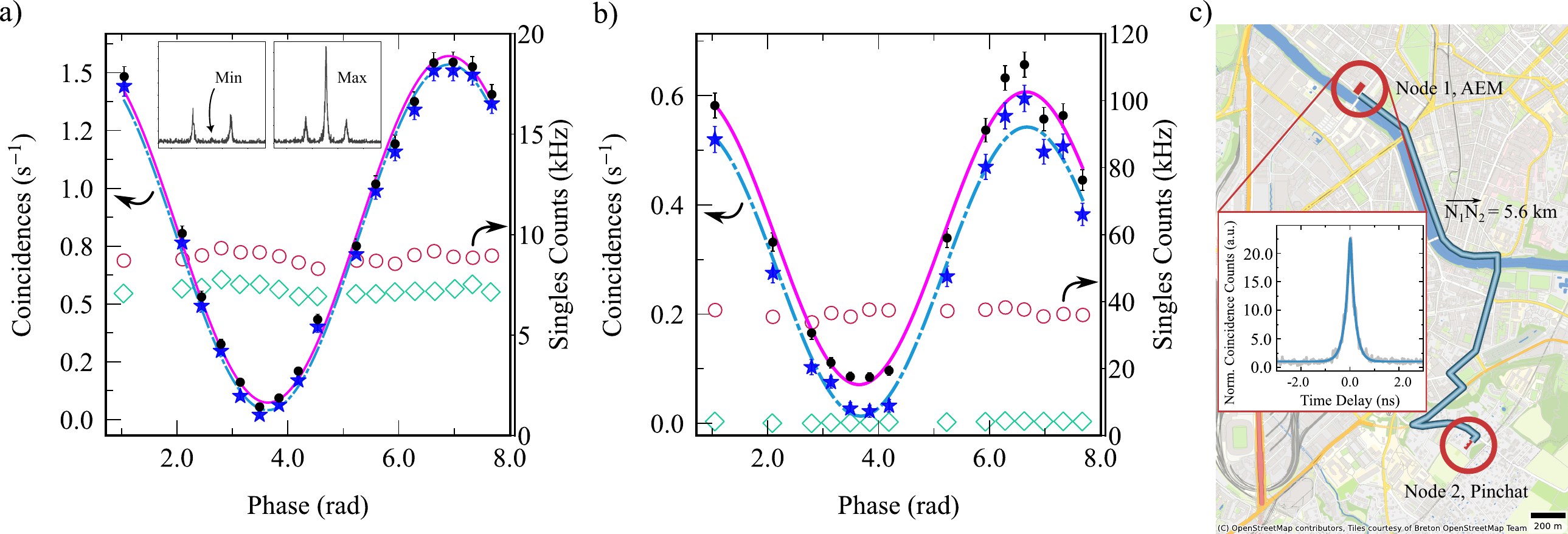}
    \caption{a) and b) Measurement of two-photon interference as a function of interferometer phase. In both plots, the non-background subtracted data is plotted (black dots), with a fit to the data with a magenta line. Shown additionally is the background-subtracted data (blue stars), with a fit to the background subtracted data shown with a blue dashed line. The right-hand side axis shows single photon counts for the signal (green diamonds) and idler (red circles). a) Local measurement, with a non-background subtracted visibility of $0.91\pm0.01$ and a background subtracted visibility of $0.95\pm0.01$. Measurements were taken at a probability of pair creation per coherence time of $p\approx6\times10^{-3}$. \textbf{Inset} (left) Maximally destructive interference correlation plot, where the middle coincidence peak is almost completely suppressed, and (right) maximally constructive interference. b) Measurement performed with a field-distributed signal photon, with a non-background subtracted visibility of 0.79$\pm$0.01 and a background subtracted visibility of 0.95$\pm$0.02. Measurements were taken at a probability of pair creation per coherence time of $p\approx5\times10^{-2}$. c) City map depicting the connection between Nodes 1 and 2 through a deployed dark fibre network across the city of Geneva. (Inset) Cross-correlation measurement after distribution through deployed fibre.}
    \label{fig:ET}
\end{figure*}

\subsection{Local Energy-Time Entanglement}

The quality of the energy-time entanglement of the photons can be determined from measuring the two-photon interference visibility as a function of the interferometer phase, in a Franson-type experiment \cite{Franson:1989}. This was initially performed with both signal and idler immediately directed into the measurement interferometer, with no distribution through additional fibre (i.e. a ``local" measurement of the energy-time entanglement). The resulting data (raw and background-subtracted) and interference curves, fitted from Eq.\ref{eq:vis}, are shown in Fig.~\ref{fig:ET} a). From the fits, the non-background subtracted visibility is found to be $0.91\pm0.01$, with a background subtracted visibility of $0.95\pm0.01$, both of which are sufficient to violate a Bell inequality \cite{Clauser:1969}. The lack of significant modulation in the single photon counts (green and red crosses for signal and idler respectively) as the interferometer phase was changed confirms the absence of single-photon interference. Measurements were taken with a probability of pair creation per coherence time of $p~\approx6\times10^{-3}$.

\subsection{Distribution of Energy-Time Entanglement through a Deployed Quantum Network}

Utilisation of the existing classical fibre network infrastructure is one of the most practical and scalable ways to develop real-world quantum networks. Recently, dedicated networks of deployed telecom fibres have been implemented as test-beds for quantum communication \cite{Joshi:2020, Bersin:2024, Sena:2025, Luo:2026}. The Geneva Quantum Network is a recent addition to these examples, comprising 7 nodes and $\sim$300\,km of deployed fibre thus far, distributed over the canton of Geneva in Switzerland. This work demonstrates proof-of-principle distribution of energy-time entanglement between two nodes in the network, using a loop-back configuration over 11.2\,km of metropolitan dark fibre, in order to demonstrate the potential of the PPLN MRR photon-pair source for use in deployed quantum networks. A layout as shown in Fig.~\ref{fig:ET} c) was used where a local measurement at Node 1 was performed with the heralding photon (in this case the idler), with the signal photon distributed to a remote Node 2 and returned to Node 1 for measurement via the same interferometer, however with a delay relative to the heralding photon of $>$\SI{55}{\micro\second}. The additional loss added by the loop-back configuration was $\sim$9\,dB.

Fig.~\ref{fig:ET} b) shows the two-photon interference data and fit from Eq.~\ref{eq:vis} as a function of interferometer phase for this architecture. Even though the heralding photon was detected over \SI{55}{\micro\second} before the signal photon was measured and detected, the raw two-photon interference visibility of the state was measured to be 0.79\,$\pm$\,0.01, and with background subtraction we again retrieve a net visibility of 0.95\,$\pm$\,0.02, both of which are sufficient to violate a Bell inequality \cite{Clauser:1969}. This shows that even when highly temporally separated and distributed through fibre, strong non-local correlations persist. The decrease in interference visibility using the raw coincidence counts compared to the local entanglement case can be attributed to additional noise from the use of higher pump powers, leading to larger background noise from the pump and increased Raman scattering in the fibres and chip.

\section{Conclusion}

This work has presented an entangled photon-pair source based on periodically poled TFLN in an MRR racetrack configuration. By interfacing the MRR with an all-fibre setup and off the shelf components, a simple, flexible source of telecom photons which can be either CW or pulsed is demonstrated. Even with CW pumping, the source generates high-purity photons, with a background-subtracted $g^{(2)}_{ss}(0)$ of 1.97$\pm$0.04, and a raw $g^{(2)}_{ss}(0)$ which can be improved with additional filtering or through pumping the source at $\sim$775\,nm. The source produces high-visibility energy-time entangled photon pairs which are suitable for quantum network applications. A proof-of-principle demonstration of energy-time entanglement distribution through a deployed quantum network showed that the energy-time entanglement persists when the signal photon is distributed through a deployed fibre network and detected over \SI{55}{\micro\second} after the idler, with entanglement sufficient to violate a Bell inequality even without background subtraction. Straightforward improvements to the filtering, including filtering on the idler arm with 50\,GHz FWHM bandwidth (i.e. $\le1\times$FSR), would lead to significant improvements to the CAR. These results, along with the simple nature of the setup, show the potential that integrated PPLN micro-ring resonators have as photon sources for use in deployed quantum networks.

\begin{acknowledgments}
We thank Rob Thew for helpful discussions and supporting the project. We acknowledge the Geneva Quantum Network (\url{https://geneva-quantum-network.ch/}) for use of the infrastructure throughout the project. This work was supported by the Swiss National Science Foundation (SNF) under grant number 216493 (HEROIC). T.B. and M.W. are supported by the Swiss National Science Foundation through Ambizione Grant No. PZ00P2$\_$216153. The samples were fabricated in the EPFL Center of MicroNanoTechnology (CMi) and the Institute of Physics (IPHYS) cleanroom.
\end{acknowledgments}

\section*{Author Declarations}

\subsection*{Conflict of Interest}
The authors declare no conflicts of interest.

\section*{Data Availability}
Data available on request from the authors.

\bibliography{Bibliography}

\end{document}